\documentclass[11pt]{article}
\usepackage{geometry}               
\usepackage{booktabs}
\usepackage{amsmath}
\usepackage{amsthm}
\usepackage{mathtools}
\usepackage{float}
\usepackage{placeins}
\usepackage{mathrsfs}
\usepackage{graphicx}
\usepackage{amssymb}
\usepackage[ruled]{algorithm}
\usepackage{algpseudocode}
\usepackage{caption}
\usepackage{subcaption}
\usepackage{authblk}
\newcommand{\keywords}[1]{\textbf{Keywords:} #1}

\newcommand{\cR}{{\cal R}}
\newcommand{\cS}{{\cal S}}

\newcommand{\bx}{{\mathbf x}}
\newcommand{\by}{{\mathbf y}}
\newcommand{\bn}{{\mathbf n}}
\newcommand{\bC}{{\mathbf C}}
\newcommand{\bej}{{\mathbf e_j}}
\newcommand{\bes}{{\mathbf e_s}}
\newcommand{\ber}{{\mathbf e_r}}

\newcommand{\prob}{\text{I\kern-0.15em P}}
\newcommand{\E}{\mathbb{E}}

\theoremstyle{plain}

\newtheorem{lemma}{Lemma}

\theoremstyle{definition}

\theoremstyle{remark}
\newtheorem*{rem}{{\bf Remark}}

\title{Joint Admission Control and Embedding for Stochastic Virtual Network Requests}
\author{D. Cuesta\footnote{Corresponding author. E-mail: dcuesta@laas.fr}, O. Brun, M. Jonckheere, B. Prabhu}
\affil{LAAS-CNRS, University of Toulouse, CNRS, 31400 Toulouse, France.\\ {E-mails: dcuesta@laas.fr, brun@laas.fr,  matthieu.jonckheere@laas.fr, balakrishna.prabhu@laas.fr}}

\date{}                                   

\begin{document}
\maketitle

\begin{abstract}
This paper studies the VNF Forwarding Graph embedding (VNF-FGE) problem in a stochastic setting with multiple classes of virtual network requests. Requests arrive as independent Poisson processes, occupy bandwidth and VNF-instance resources for exponential holding times, and yield class-dependent rewards when admitted and successfully deployed. The goal is to determine admission and routing rules that maximize the total expected reward in steady state. We propose scalable heuristics for two settings:  \textit{full-information}, where the network topology, capacities, and class requirements are known; and \textit{partial-information}, where only class labels, partial congestion information, and outcomes are observed. For the full-information case, we use a combination of projected gradient and fixed-point approximations; and for the partial-information case, we use a reinforcement-learning approach (SAGE) to learn routing probabilities from limited observations. Numerical experiments illustrate the performance of the methods.
\end{abstract}


\section{Introduction}
\label{Introduction}

\begin{figure}[!h]
\begin{centering}
	\includegraphics[trim={0cm 0cm 0cm 0cm},width=0.7\textwidth]{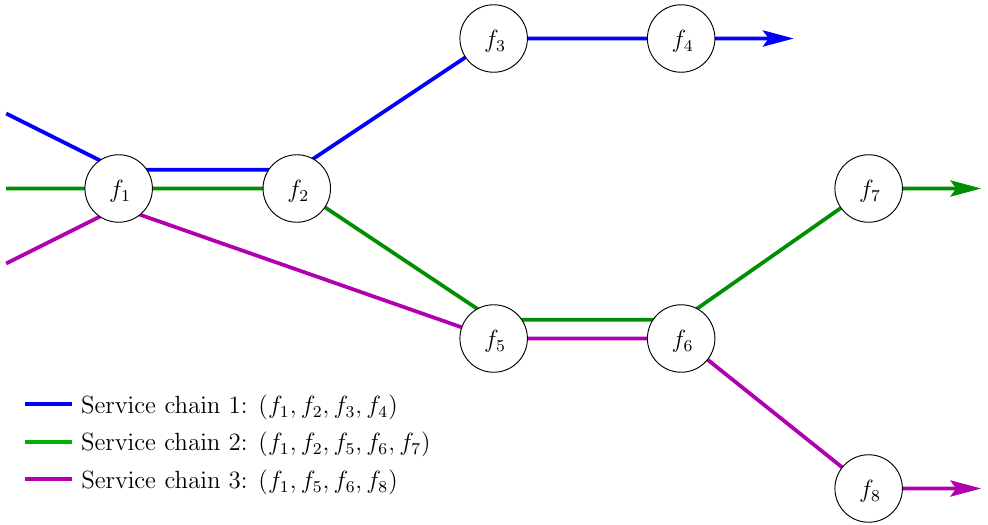}
	\caption{An example of VNF-FG.}
	\label{fig:VNF chain}
\end{centering}
\end{figure}

Network Function Virtualization (NFV) replaces expensive, specialized hardware with flexible software versions called virtual network functions (VNFs) that run on standard servers. This allows providers to lower costs and create ``network slices", which are isolated, custom-made virtual networks tailored for specific applications. A virtual network (VN) is defined as a set of VNFs through which data packets should flow. The  virtual links established between these network functions are described by a VNF Forwarding Graph (VNF-FG). The simplest example is that of a Service Function Chain (SFC) in which data packets emitted by a source node should go through a sequence of network functions before reaching their destination. Note that, as shown in Figure \ref{fig:VNF chain}, it is possible to define multiple Service Function Chains (SFCs) in the same VNF-FG, each one corresponding to a particular network processing path in the VNF-FG. A classifier is in charge of dynamically steering traffic flows to the appropriate SFC.

The VNF Forwarding Graph embedding (VNF-FGE) problem is a key problem in that context~\cite{Herrera2016}. It amounts to mapping VN requests to a given physical substrate network. Two types of decisions have to be made for each request: (a) where to run the network functions, and (b) how to interconnect them in the physical network. They are made so as to optimize a certain performance objective. 

This problem has been studied in the deterministic offline setting in which a set of VN requests have to be established in a physical network. The goal is usually to establish as many requests as possible, while optimizing the resource utilization of the substrate network and satisfying a number of technical constraints (e.g., some VNFs should be placed in the vicinity of end users). This offline problem is an extension of the Virtual Network Embedding problem \cite{Fischer2013,Laghrissi2019} which is known to be NP-hard~\cite{Amaldi2016}. The problem has also been studied as an online optimization problem in \cite{Soualah2018,Mechtri2016,Carpio2017,Quang2019}. Here, it is assumed that VN requests arrive over time at unknown instants. Each VN request has its own characteristics (such as its VNF-FG and its traffic demand). As it may happen that some VN requests cannot be established due to the lack of resources, the goal is usually to minimize the blocking rate of requests. 

A common drawback of the above-mentioned works is that they follow a myopic approach, in which the placement of VN requests is optimized without considering the impact of decisions on future requests. As future requests are not known, a more comprehensive approach is not possible in a deterministic setting but should rely on probabilistic assumptions regarding future VN requests.
 
To the extent of our knowledge, the present paper is the first one to address the VNF-FGE problem in a stochastic setting. We assume that there are several classes of VN requests, where each class corresponds to an SFC with known resource requirements. Requests arrive randomly over time according to Poisson processes and, if the requests are admitted and deployed, they remain for an exponential amount of time. The goal is to devise request mapping policies with a low blocking probability. More generally, if each admitted VN request generates a reward, the goal is to design policies that maximize the total expected reward, assuming that costly requests can be rejected if it is more profitable. The problem at hand is thus to determine the  admission control rules and the embedding strategy that jointly optimize the total expected reward. As the optimal policy is out of reach for large networks, we focus on state-independent policies, that is, policies in which routing decisions do not depend on the state of the system.

On the one hand, we consider the setting in which the decision-maker has access to a full model of the system, including the network topology, capacity constraints, the VNF-FG and the resource requirements of each request class. In principle, one can optimize routing probabilities by evaluating steady-state blocking and applying gradient-based methods. In large networks, however, exact evaluation requires constructing a state space whose size grows prohibitively fast, making such exact approaches impractical or even infeasible. This motivates scalable approximation strategies that avoid state space construction, for instance, replacing exact loss probabilities with tractable fixed-point approximations, which can remain accurate in relevant regimes and may recover the same optimizer in some cases.

On the other hand, we address regimes in which the decision-maker cannot rely on a complete or explicit description of the network and request constraints. Such situations arise, for example, when the system is operated as a black box, when it spans multiple administrative domains (so that the full topology or some capacity constraints are not observable), or when capacity constraints vary over time.  In these settings, the controller may observe only the class of each request, limited congestion information (such as the current number of ongoing SFCs on each route), and the realized outcome (such as whether the request was blocked due to insufficient resources, or the resulting reward), while still needing to learn effective routing probabilities. We tackle this model-free regime with a reinforcement-learning approach based on SAGE (introduced in \cite{Comte2025SAGE}), a policy-gradient method that exploits the product-form structure of stochastic networks.

The paper is organized as follows. We first introduce our terminology and provide an informal problem description in Section \ref{sec:prob-description}. The problem is formally stated in Section \ref{sec:problem-statement}. Section \ref{sec:projected-gradient-algorithm} is devoted to the full-information case for which we propose exact and approximate gradient-based methods. The learning-based approach is discussed in Section \ref{sec:learning-based-method} for situations in which gradient algorithms cannot be applied or are computationally too expensive. Numerical results are presented in Section \ref{sec:numerics}. Finally, some conclusions are drawn in Section \ref{sec:conclusion}.

\section{Informal Problem Description}
\label{sec:prob-description}
We are given a physical substrate network in which some nodes have the required compute and storage resources to host VNFs. These nodes will be called the \emph{function nodes} in the following. A function node corresponds to a logical entity representing reserved computing and storage capacity in a data centre for executing one or more instances of a particular VNF. The number of available VNF instances represents the capacity of the function node. Note that multiple function nodes may be colocated in the same data centre, in which case those function nodes are interconnected by the data centre network. Colocated function nodes are represented as fully connected nodes, with infinite capacity for the links between them.

\begin{figure}[!t]
	\begin{centering}
		\includegraphics[trim={0cm 0cm 0cm 0cm},width=0.475\textwidth]{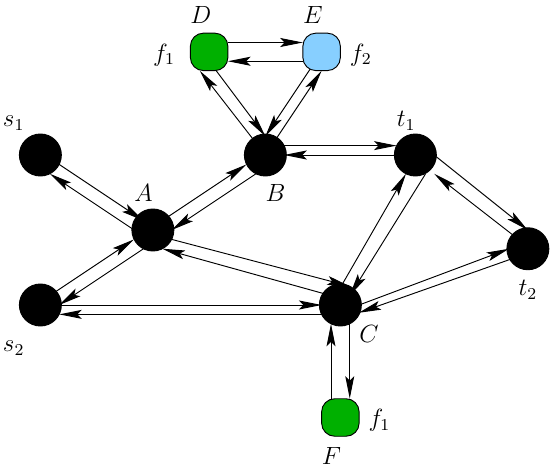}
		\caption{A simple example network, in which we assume that VNF $f_1$ may be executed at nodes $D$ and $F$, whereas VNF $f_2$ is only available at node $E$.}
		\label{fig:net-example}
	\end{centering}
\end{figure}

Figure \ref{fig:net-example} provides a simple example of the setting considered in the paper. In this example, there are two VNFs, $f_1$ and $f_2$, and three function nodes, nodes $D$, $E$ and $F$, hosting instances of VNFs $f_1$, $f_2$ and $f_1$, respectively. In this example, it is assumed that function nodes $D$ and $E$ are colocated in the same data centre which is connected to node $B$. Note also that instances of VNF $f_1$ may be reserved either at node $D$ or at node $F$.

The resources of the substrate network are used to serve VN requests. We assume that there are multiple classes of VN requests. Each class is characterized by a source and a destination node, and a sequence of VNFs through which the corresponding traffic must flow.  The sequence is called the \emph{Service Function Chain} (SFC) associated with this class of VN requests. There are usually multiple possible deployment choices for an incoming request. For instance, in the example of Figure \ref{fig:net-example}, we consider two classes of VN requests. VN requests of class $1$ correspond to VN established between nodes $s_1$ and $t_1$ and such that the traffic in the VN must flow through VNF $f_1$ and $f_2$ in that prescribed order. VN requests of class $2$ correspond to VN established between nodes $s_2$ and $t_2$, and the corresponding traffic has to flow through VNF $f_2$. Note that in this example, there are multiple resource allocations for both classes of requests. For instance, a class-$1$ request could be deployed by executing the required instances of  $f_1$ at node $F$ and the required instances of $f_2$ at node $E$. Another possible solution would be to use function nodes $D$ and $E$. Depending on the placement decision for the VNFs, there are also multiple choices possible for the paths used in the network to interconnect those VNFs. 

In the following, we shall assume that VN requests of each class arrive randomly over time according to Poisson processes and, if admitted and deployed, they remain in the network for a random duration whose probability distribution depends on the class of the request. The resources allocated to a VN request are reserved for this request and cannot be used by other VN requests as long as the request is present in the system. A VN request is necessarily rejected if there are not enough available resources in the substrate network at the time of its arrival. On the other hand, there is a reward for each VN request that is admitted and deployed in the substrate network. The reward depends on the class of the VN request, as some requests are deemed more valuable than others. Informally, the goal is to maximize the long-term reward earned by the decision-maker.

\begin{figure}[!t]
	\begin{centering}
		\includegraphics[trim={0cm 0cm 0cm 0cm},width=0.475\textwidth]{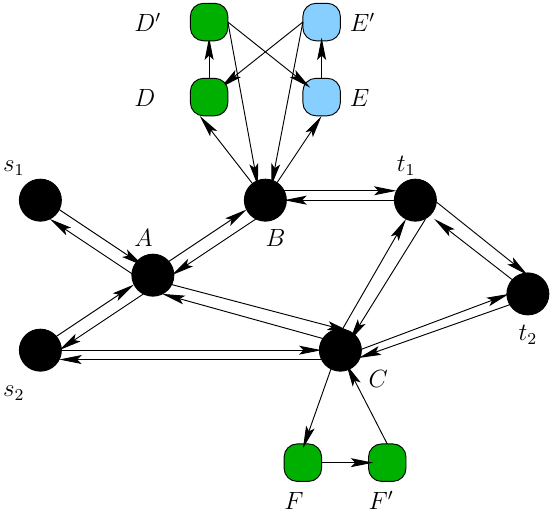}
		\caption{Auxiliary network with duplicated function nodes and virtual links for the example of Figure \ref{fig:net-example}. }
		\label{fig:expanded-network}
	\end{centering}
\end{figure}

The problem at hand amounts to deciding whether to admit an incoming VN request and, if it is admitted, selecting a single path through the network for this request such that the corresponding function nodes are visited in the prescribed order and so that a certain performance objective is optimized. We shall shortly discuss the performance objective to be optimized, but we would first like to remark that a first difficulty is related to the fact that capacities are associated both to transmission links (in terms of bandwidth units) and to function nodes (in terms of number of VNF instances). In practice, it is much more convenient to work with a model in which only links have limited capacities. This can be easily accomplished by using a standard graph transformation in which each function node is duplicated and an artificial edge is introduced between the two copies. The capacity of this edge represents the number of available VNF instances at that function node. Figure \ref{fig:expanded-network} shows the construction of the auxiliary network with duplicated function nodes and virtual links for the example network in Figure \ref{fig:net-example}.

\section{Problem Statement}
\label{sec:problem-statement}
The auxiliary network with duplicated function nodes and virtual links introduced in Section \ref{sec:prob-description} is represented as a directed graph $G=(V,E)$, where $V$ is the set of nodes and $E$ is the set of links. We denote by $J$ the number of links. The capacity of edge $j$ is $C_j$ circuits, and it represents either the number of bandwidth units available on that link if it is a ``normal" link, or the number of VNF instances available if it is an artificial link. We use the term "circuit" to refer to both types of resources.

There are $K$ classes of VN requests. Requests of class $k$ arrive according to a Poisson process at rate $\lambda_k$ and, if admitted and deployed, they remain in the network for an exponentially distributed amount of time with  mean $1/\mu_k$. We denote by $\rho_k=\lambda_k/\mu_k$ the offered traffic of class $k$, that is, the mean number of class-$k$ requests that would be present in an infinite-capacity network. It is assumed that the holding times of VN requests are independent of the arrival processes, the holding times of other requests, and the routes used to establish them.

We let $\cR_k$ be a set of feasible routes for class-$k$ requests, and denote by $\cR$ the set of all routes. To simplify notation, we assume that they are numbered from $1$ to $R$, so that the index of a route uniquely identifies both the route itself and the request class. We define $a_{j,r}$ as the number of circuits reserved on link $j$ for a request routed on route $r$. When a class-$k$ request arrives, it is assigned to route $r\in \cR_k$ with a fixed routing probability, and it is deployed on $r$ only if there are at least $a_{j,r}$ free circuits on each link $j\in r$; otherwise, it is blocked.  Defining $n_r(t)$ as the number of requests present on route $r$ at time $t$, the state of the system at time $t$ is described by the vector $\bn(t)=\left ( n_r(t) \right )_{r \in \cR}$, which belongs to the  feasible-state set
\[
\cS(\bC)= \left \{ \bn \in \mathbb{Z}_+^R \ : \ A \, \bn \leq \bC \right \},
\] 
\noindent  where $A=[a_{j,r} ]_{j \in E, r \in \cR}$ and $\bC=(C_j)_{j \in E}$.

A request arriving at time $t$ and assigned to route $r$ is therefore deployed on $r$ only if 
\begin{equation}
a_{j,r} \leq C_j - \sum_{p \in \cR}  a_{j,p} n_{p}(t), \quad \mbox{for all } j \in r, \label{eq:residual-nb-circuits}
\end{equation}
or equivalently, if 
\(
\bn(t)\in \cS(\bC-A  \mathbf{e_r}).
\)
The RHS of \eqref{eq:residual-nb-circuits} represents the residual number of circuits on link $j$. If the request is admitted and deployed, it generates a revenue of $w_r$ (which depends only on the class of the request, that is, $w_r=w_k$ for $r\in \cR_k$) and simultaneously holds $a_{j,r}$ circuits on each link $j \in r$ for the duration of the request. Our goal is to determine an admission control and dynamic routing policy to maximize the total expected reward in steady state. 

We restrict ourselves to state-independent policies $\bx$, that is, 
policies in which routing decisions do not depend on the state of the system $\bn$. For such policies, we denote 
\[x(r) = \prob \left [ \mbox{Admit an arriving class-$k$ VN request to route $r$} \right ], \qquad r\in\cR_k,\]
\noindent under the constraint $\sum_{r \in \cR_k} x(r) \leq 1$ for every class $k$. So the class-$k$ VN requests arrive on route $r \in \cR_k$ according to a Poisson process with rate $\lambda_r=\lambda_k x(r)$ and the corresponding offered traffic is $y_r=\rho_k x(r)$. Note that the inequality $\sum_{r \in \cR_k} x(r) \leq 1$ may be satisfied as a strict inequality even though there is enough capacity in the network for admitting a new class-$k$ request in order to save resources for more profitable requests.

Under any state-independent policy $\bx$,  the stochastic process $\left \{ \bn(t) \right \}_{t \geq 0}$ is a continuous-time Markov chain over the state space $\cS(\bC)$ (more specifically, over a subset of $ \cS(\bC)$ when $x(r)=0$ for some route $r$), with a unique stationary distribution $\pi$. 

We would like to determine the admission control and routing policy $\bx$ which maximizes the total network revenue

\begin{equation}
W(\by) = \sum_{r \in \cR} w_r  \E \left [ n_r(t) \right ],
\label{eq:obj-function}
\end{equation}

\noindent where the expectation is taken with respect to the invariant distribution $\pi$ obtained under policy $\bx$.

 As discussed in \cite{Kelly1986}, the unique stationary distribution $\pi$ associated with the state-independent policy $\bx$ has the following product-form:  

\begin{equation}
\pi(\bn) = \frac{1}{G(\bC)} \prod_{r \in \cR} \frac{y_r^{n_r}}{n_r!}, \quad \mbox{for all } \bn \in \cS(\bC) ,
\label{eq:pf}
\end{equation}

\noindent where the normalizing constant $G(\bC)$ is given by

\begin{equation}
G(\bC) = \sum_{\bn \in \cS(\bC)} \prod_{r \in \cR} \frac{y_r^{n_r}}{n_r!}.
\label{eq:norm-cst}
\end{equation}

The blocking probability of route $r$, denoted by $L_r(\bC)$, satisfies

\begin{equation}
1-L_r(\bC) = \sum_{\bn \in \cS(\bC-A \mathbf{e_r})} \pi(\bn) = \frac{G(\bC-A \mathbf{e_r})}{G(\bC)},
\label{eq:loss-proba}
\end{equation}

\noindent and the carried traffic on route $r$ is

\begin{align*}
\E \left [ n_r(t) \right ] & = \sum_{\bn \in \cS(\bC)} n_r \pi(\bn), \\
& = y_r \sum_{\bn \in \cS(\bC), n_r\geq 1}  \frac{1}{G(\bC)} \prod_{i\neq r} \frac{y_i^{n_i}}{n_i!} \, \frac{y_r^{n_r-1}}{(n_r-1)!}, \\
& = y_r \sum_{\bn \in \cS(\bC-A \mathbf{e_r})} \pi(\bn), \\
& = y_r (1 - L_r(\bC)).
\end{align*}

\noindent It follows that

\begin{equation}
W(\by)= \sum_{r \in \cR} w_r y_r (1-L_r(\bC)).
\label{eq:obj-func-with-loss}
\end{equation}

To convert the inequality constraints  $\sum_{r \in {\mathcal R}_k} y_r \leq \rho_k$ for all  $k=1,\ldots,K$ into equalities, for each class $k$ we introduce an artificial route with only one link, say route $0$, and set ${\mathcal R}_k^{\ast}={\mathcal R}_k\cup \{0\}$. A rejected class-$k$ request is modeled as being routed on route $0$ for this class, with $C_0=\infty$, $L_0({\mathbf C})=0$ and $w_0=0$. Denoting by ${\mathcal R}^{\ast}$ the set of all routes including these fictitious routes (one per class), the optimization problem can be formulated as follows:

\begin{align}
\mbox{Maximize} \enskip & W({\mathbf y}) = \sum_{r \in {\mathcal R}^{\ast}} w_r y_r (1-L_r({\mathbf C})), \nonumber \\
\mbox{s.t.} \enskip & \nonumber \\
& \sum_{r \in {\mathcal R}_k^{\ast}} y_r = \rho_k, \quad k=1,\ldots,K, \label{eq:const-W}\\
& y_r \geq 0\quad \forall r\in {\mathcal R}^{\ast}. \nonumber
\end{align}

\begin{rem}
Introducing $z_k=1-\sum_{r \in \cR_k} x(r) \, (1-L_r(\bC))$, which represents the overall blocking probability of a class-$k$ VN request, we have $W=\sum_{k=1}^K w_k \rho_k (1-z_k)$. As $\sum_{k=1}^K w_k \rho_k$ is a constant,  maximizing $W$ is equivalent to the following minimization problem

\begin{align*}
\mbox{Minimize} \enskip & \sum_{k=1}^K w_k \rho_k z_k, \\
\mbox{s.t.} \enskip &  \\
& \sum_{r \in \cR_k} x(r) \leq 1, \quad k=1,\ldots,K,\\
& x(r) \geq 0\quad  \forall r\in \cR. 
\end{align*}
\end{rem}

\section{Projected gradient method}
\label{sec:projected-gradient-algorithm}

In this section, we address the case in which the decision-maker has access to a full model of the system, including the network topology, capacity constraints, and the resource requirements of each request class. This full-information setting enables model-based optimization of state-independent routing policies: one can evaluate (exactly or approximately) the steady-state performance of a given policy and update routing probabilities using gradient-based methods. 

\subsection{Gradient Algorithm}
\label{grad-alg}
For maximizing $W$ as expressed in \eqref{eq:obj-func-with-loss}, we first consider a gradient algorithm based on the product-form probability distribution \eqref{eq:pf}. 

\begin{lemma}
\begin{equation}
\frac{\partial W}{\partial y_r}(\by)= w_r (1-L_r(\bC)) + \sum_{s \in \cR} w_s y_s \, (1-L_s(\bC)) \, \left [
(L_r(\bC) - L_r(\bC-A \bes))
\right ],
\label{eq:dW_drhok}
\end{equation}
\label{lem:dW_drhok}
\end{lemma}
\begin{proof}
See Appendix \ref{app:proof-lem:dW_drhok}.
\end{proof}

Algorithm \ref{alg:grad-compute} describes the procedure for computing the gradient $\nabla W=\left ( \frac{\partial W}{\partial y_r} \right )_{}^T$ of our objective function with respect to the decision variables $y_r$, $r \in \cR$.

\begin{algorithm}
\caption{Algorithm for computing $\nabla W$ \label{alg:grad-compute}}
\begin{algorithmic}[1]
\State Compute $G(\bC)$ with \eqref{eq:norm-cst}
\For{$s \in \cR$}
	\State Compute $G(\bC-A\bes)$ with \eqref{eq:norm-cst}
	\State $1-L_s(\bC)= G(\bC-A\bes)/G(\bC)$
	\For{$r \in \cR$}
		\State Compute $G(\bC-A(\bes+\ber))$ with \eqref{eq:norm-cst}
		\State $1-L_r(\bC-A\bes)= G(\bC-A(\bes+\ber))/G(\bC-A\bes)$
	\EndFor
\EndFor
\For{$k=1,\ldots,K$}
	\For{$r \in \cR_k$}
		\State Compute $\frac{\partial W}{\partial y_r}$ with \eqref{eq:dW_drhok}
	\EndFor
\EndFor 
\end{algorithmic}
\end{algorithm}

The crucial steps in Algorithm \ref{alg:grad-compute} are the computations of the normalization constants $G(\bC)$, $G(\bC-A\bes)$ and $G(\bC-A(\bes+\ber))$ for all $s,r \in \cR$. This is clearly feasible only for small networks, that is, for networks such that the size $S=\left | \cS(\bC) \right |$ of the state space remains relatively small. If $N_r$ denotes the maximum number of requests that can be accommodated on route $r\in\cR$, then $S\leq\prod_{r\in\cR}(N_r+1)$. Consequently, doubling all link capacities may increase this upper bound by approximately a factor $2^R$ for large capacities.

This problem can be solved using any feasible direction method. Starting from a feasible initial point
${\mathbf y}^{(0)}=\left ( y_r^{(0)}\right )_{r \in {\mathcal R}^{\ast}}$, these methods update the current solution ${\mathbf y}^{(t)}$ at iteration $t$
as follows
 
\begin{equation}
\label{eq:proj-upd}
{\mathbf y}^{(t+1)} = {\mathbf y}^{(t)} + \alpha_t \, \Delta {\mathbf y}^{(t)},   
\end{equation}

\noindent $\Delta {\mathbf y}^{(t)}$ is a feasible ascent direction at point ${\mathbf y}^{(t)}$ and  $\alpha_t$ is the step size (chosen class by class).

\subsection{Approximated gradient}
\label{sec:approx-grad}

For large networks, an alternative approach is to assume that links block independently, that is, that for every link $j \in E$ and every class $k=1,\ldots,K$,  there exists a parameter $B_{k,j} \in [0,1]$  such that

\begin{equation}
1 - L_r(\bC) = \prod_{j \in r} (1-B_{k,j}), \quad \mbox{for all } r \in \cR_k.
\label{eq:loss-proba-independence}
\end{equation}

The parameter $B_{k,j}$ represents the blocking probability of class-$k$ requests on link $j$. This assumption is known to be asymptotically correct when offered traffics and link capacities are increased together at the same rate, in which case the parameters $B_{k,j}$ can be obtained as the solution of an optimization problem \cite{Kelly1986}. Under the above assumption, one can apply the well-known reduced-load approximation to determine these parameters~\cite{Chung1993}. Let $E_{k}(\nu_1,\ldots,\nu_K; C)$ be a function which returns the class-$k$ blocking probability on a single link with capacity $C$ and offered traffic $\nu_i$ for class-$i$ requests, $i=1,\ldots,K$. Under the so-called Knapsack approximation~\cite{Chung1993}, the $B_{k,j}$ are obtained as the solutions of the non-linear equations

\begin{equation}
B_{k,j}  = E_k \left ( \nu_{1,j},\ldots,\nu_{K,j}; C_j \right ), \quad \mbox{for all } j \in E, k=1,\ldots,K,
\label{eq:reduced-load-approx}
\end{equation}

\noindent where

\[
\nu_{k,j} = \sum_{r \in \cR_k, j \in r} y_r \prod_{\ell \in r \setminus \{j\}} (1-B_{k,\ell}).
\]

The above system of non-linear equations is usually solved using a fixed-point algorithm. A similar but less accurate approximation scheme was also proposed by Kelly in \cite{Kelly1986}. It is known that there exists a solution to equations \eqref{eq:reduced-load-approx} but this solution is not necessarily  unique (note that it is unique for the approximation scheme proposed in \cite{Kelly1986}). It is also shown in \cite{Chung1993} and \cite{Kelly1986} that the approximation \eqref{eq:loss-proba-independence}-\eqref{eq:reduced-load-approx} converges to the correct values under a limiting regime in which offered traffics and link capacities are scaled up together. The function $E_{k}(\nu_1,\ldots,\nu_K; C)$ is usually implemented either as the Erlang-B function when $a_{j,r}=1$ for all links $j$ and routes $r$, or as the Kaufman-Roberts algorithm for multi-rate loss networks~\cite{Kaufman1981,Roberts1981}. Using \eqref{eq:loss-proba-independence}-\eqref{eq:reduced-load-approx}, one can obtain an approximation of the end-to-end loss probabilities in large networks that are required in \eqref{eq:dW_drhok} for the computation of $\nabla W$.

\begin{rem}
We note that \cite{Kelly1990} and \cite{Farago1995} also derive expressions for the partial derivatives $\partial W/\partial y_r$, but their formulas differ from \eqref{eq:dW_drhok}. In our approach, the gradient is first derived from the function $W$, and only afterwards we approximate the blocking probabilities appearing in the resulting expression using the reduced-load approximation. In contrast, \cite{Kelly1990,Farago1995} start approximating the objective function $W$ by substituting the blocking probabilities via the reduced-load approximation and then they differentiate the already approximated function $W$. Since differentiation and approximation do not commute in general, the resulting gradients are different. 
\end{rem}

\subsection{Projected Gradient}
\label{sec:proj-grad}

We apply projected gradient ascent to optimize the long-run reward $W$ over state-independent routing policies. In
practice, the step size is chosen class by class, so $\alpha_t$ depends on the class $k$ (i.e., we use $\alpha_{t,k}$).

In the projected-gradient algorithm, we can consider the direction $\Delta \by$ at point $\by$ computed as follows

\[
\Delta y_r = \frac{\partial W}{\partial y_r}(\by)  - \frac{1}{\left | \cR_k^{\ast} \right |} \sum_{i \in \cR_k^{\ast}}
\frac{\partial W}{\partial y_i}(\by), \quad \mbox{for all } r \in \cR_k^{\ast},
\]

where $ \frac{\partial W}{\partial y_0}(\by)$ is set as 0. Since by construction

\begin{equation}
\label{eq:sum-delta-0}
\sum_{r\in \cR_k^{\ast}} \Delta y_r=0,
\end{equation}

\noindent it follows from \eqref{eq:proj-upd} that

\[
\sum_{r\in \cR_k^{\ast}}  y^{(t+1)}_r =
\sum_{r\in \cR_k^{\ast}}  y^{(t)}_r\text{ for all }  t\geq 0,
\]
which implies that $\by^{(t+1)}$ satisfies the flow conservation constraint \eqref{eq:const-W}. The inconvenient aspect is that the step size $\alpha_t$ cannot be positive when we are on the border of the feasible region and the steepest ascent direction points outside the feasible region (e.g., when $y_0=0$ and $\Delta y_0<0$). So instead of that, we separate, for each class $k$, the projection in two cases:
\begin{itemize}
\item Case 1: if $y_{0} > 0$, or if $y_{0}=0$ and $\sum_{i\in \cR_k^{\ast}}\frac{\partial W}{\partial y_i}(\by)\leq0$, we project onto the
hyperplane that preserves the sum over all routes (real routes and extra route); this yields, for each $r\in \cR_k^{\ast}$,

\begin{equation}
\label{eq:delta-1}
\Delta y_r = \frac{\partial W}{\partial y_r} - \frac{1}{|\cR_k^{\ast}|}\sum_{i\in \cR_k^{\ast}} \frac{\partial W}{\partial y_i}.
\end{equation}

\item If $y_{0}=0$ and $\sum_{i\in \cR_k^{\ast}}\frac{\partial W}{\partial y_i}(\by)> 0$, the feasible directions must keep the class
sum fixed on the boundary, so we project onto the 
hyperplane that preserves the sum over the real routes:

\begin{equation}
\label{eq:delta-2}
\Delta y_r = \frac{\partial W}{\partial y_r} - \frac{1}{|R_k|}\sum_{i\in \cR_k^{\ast}} \frac{\partial W}{\partial y_i} \textbf{ if } r\in\cR_k  \textbf{ and } \Delta y_0=0.
\end{equation}

\end{itemize}

Note that setting $\Delta y_r$ for all $r\in\cR_k^{\ast}$ as in \eqref{eq:delta-1} or in \eqref{eq:delta-2} is in fact equivalent to setting $\Delta y_r$ for all $r\in\cR_k$ as in \eqref{eq:delta-1} or in \eqref{eq:delta-2} respectively, and then setting $y_0=\rho_k-\sum_{i\in \cR_k} y_i$.

Once $\Delta \by$ has been computed, we also apply the following rule: coordinates already at a boundary (0 or $\rho$) and pointing outward are frozen in the step computation. 

After choosing the direction, we must choose the step size. To avoid steps that exit the feasible region, at each iteration $t$ we set a maximum step size $\beta_t$ and then choose $\alpha_t$ as the largest value in $(0,\beta_t]$ such that feasibility is preserved, that is, all $y_r$ remain nonnegative for all $r\in\cR^{\ast}$. 

To choose $\beta_t$, we can choose a fixed step size, or find the optimal one by determining the maximum of $g(\beta)=W(\by+\beta \Delta \by)$. This single-variable optimization problem can be analyzed by considering the root-finding problem as
$g'(\beta)=0$ for the optimal step size (and $g''(\beta)\leq0$). This problem can be solved using binary search or Newton's method (that is, by iterating over $\beta := \beta - g'(\beta)/g''(\beta)$). Alternatively, one can use a
simple adaptive step-size method, by setting $\beta_{t+1}=1.2 \beta_t$ if $W(\by^{(t+1)})>W(\by^{(t)})$, and $\beta_{t+1}=0.8 \beta_t$ otherwise.

\section{Learning-Based Method (SAGE)}
\label{sec:learning-based-method}
In many applications, the controller does not have access to a complete and explicit description of the network or the request constraints (e.g., topology, capacity limits, or detailed resource requirements), either because the system operates as a black box or because constraints are time-varying and only partially observable. In this setting, it is natural to approach the control problem in a reinforcement-learning framework and to learn good routing probabilities and an estimate of the maximal achievable value of $W$ directly from observed trajectories.

\subsection{Score-aware gradient estimation (SAGE)}
\label{subsec:sage-description}

Classical policy-gradient methods (e.g., actor-critic) estimate policy gradients through the policy-gradient theorem~\cite{Sutton1998}, which typically involves a value or action-value function and therefore requires learning an additional critic. 

In a standard average-reward reinforcement learning setting, a controller interacts with a stochastic system over repeated decision epochs. Under a parametrized stationary policy, the state evolves as a Markov chain: at each epoch the controller selects an action based on the current state, receives an immediate reward, and the system transitions to a new state. The goal is to choose the policy parameters that maximize the long-run average reward (per decision epoch).

The key idea behind score-aware gradient estimation (SAGE) \cite{Comte2025SAGE} is to exploit additional analytical structure available in certain stochastic-network models: under suitable assumptions, the controlled Markov chain admits a stationary distribution with product-form structure (equivalently, it belongs to an exponential family). In those cases, SAGE yields a specific gradient decomposition that combines a stationary-distribution term (estimable from sample covariance) with a policy-score term, avoiding value-function approximation.

The resulting SAGE-based policy-gradient algorithm follows the standard loop: first sample a trajectory (or a batch of decision epochs) under the current parameters, then form a sample-based estimate of the gradient using the SAGE decomposition, and finally update the parameters via stochastic gradient ascent.

More precisely, SAGE assumes that the stationary distribution of the occupancy vector $N$ under a policy parametrized by $\theta$ can be written in the product form
\begin{equation}\label{eq:product-form}
p(n\mid\theta)\;=\;\frac{1}{Z(\theta)}\,h(n)\prod_{i} \eta_i(\theta)^{\,T_i(n)},
\end{equation}
where $Z(\theta)$ is the normalizing constant (typically intractable), $h(n)$ does not depend on $\theta$, and $\eta(\theta)=(\eta_i(\theta))_i$ and $T(n)=(T_i(n))_i$ are vectors of functions. The full state is $S=(N,K)$, where the arrival class $K$ is sampled independently of $N$ with $\mathbb{P}(K=k)=\lambda_k/\Lambda$ and $\Lambda=\sum_{k'=1}^K\lambda_{k'}$; this factor is $\theta$-independent and can be absorbed into $h(\cdot)$. Taking logarithms yields
\begin{equation}\label{eq:expfam-1}
\log p(n\mid \theta)=\bigl(\log \eta(\theta)\bigr)^\top T(n)-\log Z(\theta)+\log h(n).
\end{equation}
Let $\pi_\theta(a\mid s)$ denote the policy, i.e., the conditional distribution of the action $A$ given the state $S$ under parameter vector $\theta$. Differentiating \eqref{eq:expfam-1} yields an explicit expression for the stationary score $\nabla_\theta \log p(N\mid\theta)$ in terms of the Jacobian $D\log\eta(\theta)$ and the vector $T(N)$. Plugging this score into the average-reward gradient identity leads to the SAGE decomposition
\begin{equation}\label{eq:sage-gradient}
\nabla J(\theta)= D\log\eta(\theta)^\top \mathrm{Cov}\bigl(R,T(N)\bigr)\;+\;\mathbb{E}\!\bigl[R\,\nabla_\theta \log \pi_\theta(A\mid S)\bigr],
\end{equation}
where $J(\theta)$ is the long-run average reward per decision epoch under $\pi_\theta$, $R$ is the one-step reward, and the expectation/covariance are taken under the stationary state--action dynamics induced by $\pi_\theta$. In practice, both terms are estimated from a batch of decision epochs to obtain $\widehat{\nabla J}(\theta_m)$, which is then used in the stochastic gradient ascent update
\[
\theta_{m+1}=\theta_m+\alpha_m\,\widehat{\nabla J}(\theta_m).
\]

Empirically, \cite{Comte2025SAGE} reports faster convergence and lower variance than actor-critic when applicable, as well as more robust behavior when not all policies are stable. This motivates using SAGE here, since our stochastic-network model provides exactly the product-form structure that SAGE is designed to exploit.

\subsection{Markov Decision Process Formulation}
We make routing decisions at request arrival times. For each arrival of class $k$, the controller selects an action: a route $r\in \cR_k^*= \cR_k\cup\{0\}$ (that is, a route in $ \cR_k$, or the reject option route $0$). If $r\neq 0$, the request is deployed only if sufficient resources are available along that route; otherwise it is blocked.

We describe the Markov decision process as follows.
\begin{itemize}
  \item \textbf{State.} The state contains the current occupancies per route and the class label of the arriving request:
  \[
    S(t) = \bigl(N(t),\; K(t)\bigr),
  \]
  where $N(t)=(n_r(t))_{r\in\cR}$ encodes the occupancies, and $K(t)$ is the class of the arrival at time $t$.
  \item \textbf{Action.} Given an arrival of class $k$, the action is to choose one route $r\in \cR_k^{\ast}$ (the policy assigns zero probability to actions outside the class-$k$ block).
  \item \textbf{Reward.} Each class $k$ has an associated reward $w_k>0$. The reward equals $w_k$ if the request is deployed into the network (i.e., selected and sufficient capacity is available), and it equals $0$ if the request is rejected immediately or blocked due to lack of resources on the chosen route. 
  \item \textbf{Dynamics.} Arrivals occur by class according to Poisson processes. If an arrival of class $k$ is assigned to route $r\in \cR_k$ and sufficient capacity is available, the occupancies increase according to the resource requirements of that route. On the other hand, if this arrival is rejected by the admission controller or blocked because of insufficient capacity, the occupancies do not increase. Requests that are deployed remain in the network for an exponentially distributed time and then depart, releasing their resources; thus the occupancies evolve through both successful arrivals and departures. After each transition, a new class arrival is generated according to the arrival processes.
  \end{itemize}

We use a routing policy that is independent of occupancies: for each class $k$, we assign fixed probabilities over the routes of class $k$ (including rejection).  
We use a class-wise softmax parametrization of the routing probabilities, which enforces feasibility of the probabilities and provides a closed-form expression for $\nabla_{\theta} \log \pi_{\theta}(A\mid S)$.

We parameterize the routing probabilities by setting $x(r)=\pi_\theta(r\mid k)$ for all $r\in\cR_k^\ast$. Specifically, for $r\in\cR_k^{\ast}$ we set
\begin{equation}\label{eq:softmax-policy}
\pi_\theta(r\mid k)=
\frac{\exp\{\theta_{k,r}\}}
{\sum_{r'\in \cR_k^{\ast}} \exp\{\theta_{k,r'}\}}.
\end{equation}

Notice that our policy $\pi_\theta(\cdot\mid S)$ assigns probability mass only to the routes in $ \cR_k^*$, and is independent of the occupancy vector $N$.

To fit our model in the form of \eqref{eq:product-form}, we take $i=r\in\cR$, $\eta_r(\theta)=y_r(\theta)$, $T_r(N)=n_r$, and $h(\bn)=\prod_{r\in\cR}(n_r!)^{-1}$. In our simulations, we set the service rate $\mu_k=1$, so the offered load is $\rho_k=\frac{\lambda_k}{\mu_k}=\lambda_k$. 

To compare our empirical results with the analytic function $W$ defined in \eqref{eq:obj-function}, we convert the average reward per decision epoch (obtained by summing rewards over the batch and dividing by the number of arrival epochs) into an average reward rate by multiplying by the total arrival rate
\[
\Lambda=\sum_{k=1}^K \lambda_k.
\]

\section{Numerical Results}
\label{sec:numerics}
\begin{figure}[!t]
	\begin{centering}
		\includegraphics[trim={0cm 0cm 0cm 0cm},width=0.45\textwidth]{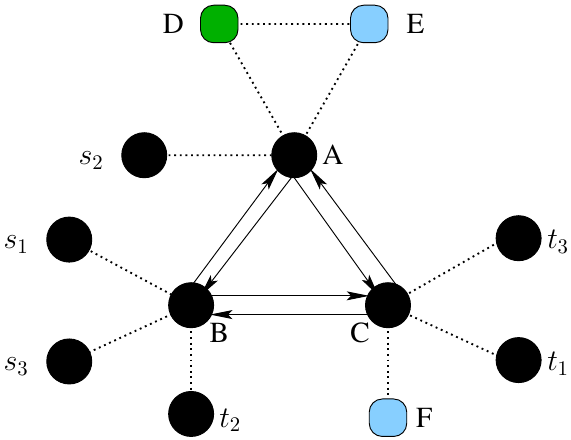}
		\caption{A simple example network, in which we assume that VNF $f_2$ (resp. $f_1$) may be executed at nodes $E$ and $F$ (resp. only node $D$). There are origin-destination pairs with SFCs $\{f_1\}$, $\{f_2\}$ and $\{f_1,f_2\}$. Dotted links have an infinite capacity in both directions.}
		\label{fig:small-net}
	\end{centering}
\end{figure}

\begin{figure}[!t]
	\begin{centering}
		\includegraphics[trim={0cm 0cm 0cm 0cm},width=0.45\textwidth]{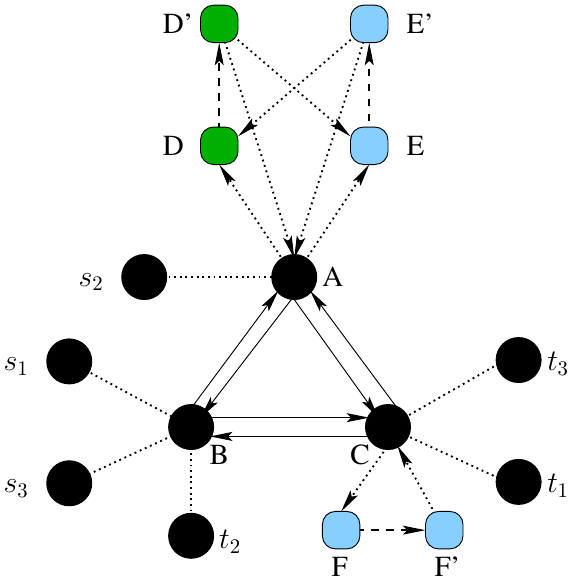}
		\caption{Auxiliary network for the network in Figure \ref{fig:small-net}.}
		\label{fig:expanded-small-net}
	\end{centering}
\end{figure}

We consider the simple example network shown in Figure \ref{fig:small-net}.
In this example, there are three routers (nodes $A$, $B$ and $C$) and three function nodes (nodes $D$, $E$ and $F$). Function node $D$ provides instances of VNF $f_1$, whereas $E$ and $F$ provide instances of VNF $f_2$. Function nodes $D$ and $E$ are colocated in the same datacenter which is connected to router $A$, whereas function node $F$ is located in another datacenter connected to router $C$. Note that the network is assumed to be symmetric, so that if there is a link between nodes $i$ and $j$, there is also a link between $j$ and $i$ with the same capacity. Dotted links are assumed to be of infinite capacity in both directions, so that there is no contention for these resources. Figure \ref{fig:expanded-small-net} shows the corresponding  auxiliary network with duplicated function nodes and virtual links, and Table \ref{tab:link-capa} gives the link capacities. 

\begin{table}
\begin{center}
\begin{tabular}{@{}l c c c c c c@{}} 
\toprule
  & $(A,B)$ & $(A,C)$ & $(B,C)$ &  $(D,D')$ & $(E,E')$ & $(F,F')$ \\
 \midrule
Capacity  & $16$ & $20$ & $12$ &  $20$ & $12$ & $8$ \\
\bottomrule
\end{tabular}
\caption{Link capacities. All other links have infinite capacity. \label{tab:link-capa}}
\end{center}
\end{table}

There are three classes of requests. Table \ref{tab:traffic-classes}  presents the source and destination nodes, the routes between these nodes, and the number of VNF instances per request required for each class. The table also gives the offered load and the number of bandwidth units required by a request on each transmission link it goes through.

\begin{table}
\begin{center}
\begin{tabular}{@{}c c c c c c c c l@{}} 
\toprule
Class $k$ & $\rho$ & src & dst & $w_k$ & $f_1$ & $f_2$ & BW & routes\\
 \midrule
$1$ & $2.0$ & $s_1$ & $t_1$ & $1$ & $2$ & $0$ & $4$ & $r_1 = \left \{ s_1, B, A ,D, D', A, C, t_1 \right \}$ \\
        &       &     &           &       &        &        &        & $r_2 = \left \{ s_1, B, C, A, D, D', A, C, t_1 \right \}$ \\
        &      &      &           &        &        &        &        & \\
$2$ & $2.4$ & $s_2$ & $t_2$ & $1$  & $0$ & $1$ & $1$ & $r_3 = \left \{ s_2,A, E, E', A, B, t_2 \right \}$ \\
       &      &       &           &         &        &        &        & $r_4 = \left \{ s_2, A, C, F, F', C, B, t_2 \right \}$ \\
        &    &        &           &         &        &        &        &   \\
$3$ & $2.128$ & $s_3$ & $t_3$ & $10$ & $1$ & $2$ & $2$ & $r_5 = \left \{ s_3, B,  A, D, D', E, E',A,C,t_3 \right \}$ \\
       &     &        &           &          &       &        &        & $r_6 = \left \{ s_3, B, A, D, D', A, C, F, F', C, t_3 \right \}$ \\
\bottomrule
\end{tabular}
\caption{Characteristics of the traffic classes. \label{tab:traffic-classes}}
\end{center}
\end{table}

\subsection{Accuracy of the reduced-load approximation}
\label{sec:accu-red-load-approx}

Assuming state-independent routing, we shall first evaluate the accuracy of the reduced-load approximation. To this end, we use the product form solution \eqref{eq:pf}-\eqref{eq:norm-cst} to compute the exact values of the end-to-end blocking probabilities as given in formula \eqref{eq:loss-proba}. The number of states is $9325$. We compare the exact values against those obtained with the so-called Knapsack approximation \eqref{eq:loss-proba-independence}-\eqref{eq:reduced-load-approx} proposed in \cite{Chung1993}\footnote{This approximation has been reported to be much more accurate than the one proposed in \cite{Kelly1986}.}. The results are given in Table \ref{tab:accuracy-knapsack}, which reports the (absolute) relative error (in \%) on the end-to-end blocking probabilities for several configurations of the per-route offered loads $\{y_r\}_{r=1,\ldots,6}$.
We express the configurations in terms of $\{y_r\}$ (rather than in terms of routing probabilities) because, for fixed network parameters, the end-to-end blocking probabilities depend on the class loads and routing only through the induced offered load on each route: if route $r$ belongs to class $k$, then $y_r=\rho_k x(r)$. Consequently, different pairs $(\rho,x)$ that yield the same vector $y$ produce the same exact and approximate blocking values, and hence the same errors. In some cases, the relative error is undefined. This occurs when the exact value of the blocking probability is $0$. Except for those cases, we see that for this example the Knapsack approximation provides acceptable results in heavy traffic regimes, but is quite inaccurate in low traffic regimes, with relative errors that can be as high as $25$ \%. To put these percentages in perspective, the corresponding nonzero blocking probabilities for the configurations in Table \ref{tab:accuracy-knapsack} are typically of order $10^{-2}$ or larger, except for route 3 in the first configuration, for which both the exact and approximate values are of order $10^{-5}$.
The main source of inaccuracy is probably the assumption that links block independently, which is not well satisfied in this example.

\begin{table}
\begin{center}
\begin{tabular}{@{}c c c c c c c c c c c c c@{}} 
\toprule
\multicolumn{6}{c}{offered traffics} & & \multicolumn{6}{c}{relative error (\%)}  \\ 
\cmidrule(r){1-6}  \cmidrule(r){8-13} 
 $y_1$ & $y_2$ & $y_3$ & $y_4$ & $y_5$ & $y_6$ & & $L_1$ & $L_2$ & $L_3$ & $L_4$ & $L_5$ & $L_6$  \\
 \midrule
0.5 & 0.5 & 0.6 & 0.6 & 0.532 & 0.532 & & 25.4 & 20.8 & 17.1 & 9.1   & 24.0 & 16.2 \\
1.0 & 0.0 & 1.2 & 0.0 & 1.064 & 0.0     & & 19.1 & --      &11.7  & --     &17.7  &17.6 \\
1.0 & 1.0 & 1.2 & 1.2 & 1.064 & 1.064 & & 17.3 & 10.8 & 22.6 & 3.1   & 16.0 & 14.0 \\
2.0 & 0.0 & 2.4 & 0.0 & 2.128 & 0.0     & & 14.0 & --      & 2.9   &--      & 12.7 & 12.7 \\
1.5 & 1.5 & 1.8 & 1.8 & 1.596 & 1.596 & & 9.8   & 3.6   & 16.0 & 0.4   & 9.5   &  9.0 \\
3.0 & 0.0 & 3.6 & 0.0 & 3.192 & 0.0     & & 8.6   & --      & 2.7   & --     & 6.7   & 7.6 \\
2.0 & 2.0 & 2.4 & 2.4 & 2.128 & 2.128 & & 6.1   & 0.6   & 9.3   & 1.4   &  6.4  & 6.3 \\
4.0 & 0.0 & 4.8 & 0.0 & 4.256 & 0.0     & & 5.8   & --      & 3.8   & --     & 3.7   & 5.1 \\
\bottomrule
\end{tabular}
\caption{Accuracy of the Knapsack approximation in \cite{Chung1993}. \label{tab:accuracy-knapsack}}
\end{center}
\end{table}

\subsection{Optimal load-sharing solution}
In this section, we maximize the network revenue $W$ in \eqref{eq:obj-func-with-loss} using the projected gradient algorithm (PG), where the gradient of the objective function is evaluated with \eqref{eq:dW_drhok}, and also  using the stochastic gradient ascent with SAGE to maximize an estimate of the total revenue $W$.

Since the gradient formula in \eqref{eq:dW_drhok} requires evaluating some end-to-end loss probabilities, we consider two variants for PG. In the exact variant, these probabilities are computed from the product-form solution  \eqref{eq:pf}-\eqref{eq:norm-cst}, which requires full information and construction of the complete state space. In the approximate variant, in both $W$ and also its gradient given by \eqref{eq:dW_drhok}, we approximate the values of these probabilities using the Knapsack approximation of  \cite{Chung1993} described in \eqref{eq:loss-proba-independence} and \eqref{eq:reduced-load-approx}.  This still requires full network and demand information to compute the approximated loss probabilities, but it avoids enumerating all states. 

Unlike the exact PG variant, SAGE does not require constructing the state space. Moreover, from the agent’s perspective, SAGE does not require explicit knowledge of the network topology or feasibility constraints; it only uses trajectory data to update the routing parameters.

For PG, we present results for both the exact and approximate variants. For each variant, we consider a fixed-step run of 300 iterations with step size $0.1$, as well as an adaptive scheme in which the step size is increased by $20$\% when the corresponding objective increases (that is, when $W(\by^{(t+1)})>W(\by^{(t)})$ for PG-exact and when $W_{\mathrm{approx}}(\by^{(t+1)})>W_{\mathrm{approx}}(\by^{(t)})$ for PG-approx), and decreased by $20$\% otherwise.
Both adaptive variants divide the step size by $5$ every $10$ iterations. They stop if the absolute change in the corresponding objective ($W$ for PG-exact and $W_{\mathrm{approx}}$ for PG-approx) remains below $10^{-6}$ for $5$ consecutive iterations. 
We plot the routing trajectory and the corresponding objective value (denoted as $W$ for PG-exact and as $W_{\mathrm{approx}}$ for PG-approx).

For SAGE, we use a batch size of $50$ and a decreasing step size $1/(1+\sqrt{t})$. We consider runs of $2000$ and $20000$ updates (i.e., totals of $10^5$ and $10^6$ arrivals, respectively). We plot performance curves computed at fixed checkpoints:

\begin{itemize}
\item Monte Carlo evaluation (MC). We evaluate at 51 checkpoints (every 40 updates for the $2000$-update run and every 400 updates for the $20000$-update run). At each checkpoint, we freeze the current routing vector and estimate $W$ as follows: we run 10 independent simulations, each of length 1000 arrivals, compute the average reward rate for each run, and then average these 10 values.

\item Exact $W$ at checkpoints. Because the network instance is small enough, we also compute the exact value of $W$ at the same checkpoints and plot it in black. This provides a direct reference for comparing learned policies and for assessing the approximation accuracy.

\item Cumulative average reward rate. Although this curve is typically very smooth because it averages from the beginning of the run, it could be useful to confirm long-run stabilization.
\end{itemize}

Recall that this instance has three traffic classes, each with two admissible routes (apart from the fictitious route representing rejection), with offered loads $2.0$, $2.4$, and $2.128$ (see Table \ref{tab:traffic-classes}). We consider the six admissible routes $r_1,\dots,r_6$ listed in that table and set $\mathcal{R}=\{1,\dots,6\}$. The vector $\bx=(x(1),\dots,x(6))$ stores the routing probabilities, where $x(i)=x(r_i)$ is the probability that an arriving job is routed to $r_i$, $i\in \cR$. The coordinates are grouped by class: $(x(1),x(2))$ correspond to class 1, $(x(3),x(4))$ to class 2, and $(x(5),x(6))$ to class 3. For class 1, the probability of automatic rejection is $1-x(1)-x(2)$, and analogously for the other classes.

We start from the initial point $\bx=\left ( 0.75, 0.25, 0.167, 0.833, 0.235,0.235\right )$, where the exact value of $W$ equals $13.202$. Note that this initial point is clearly suboptimal, since most class-$3$ traffic (whose weight is $10$) is rejected.

\begin{figure}[t]
  \centering    \includegraphics[width=0.6\textwidth]{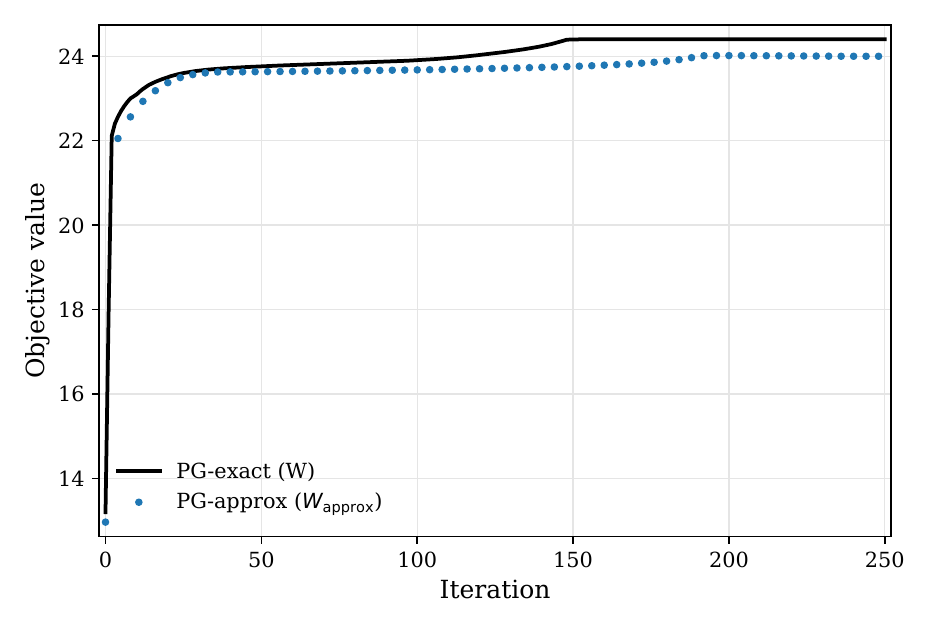}
  \caption{Objective values for PG-exact and PG-approx over the first 250 iterations; exact $W$ in black and approximate $W_{\mathrm{approx}}$ in blue.}
\label{fig:pg-W-exact-approx} 
\end{figure}

\begin{figure}[t]
  \centering
    \includegraphics[width=0.6\textwidth]{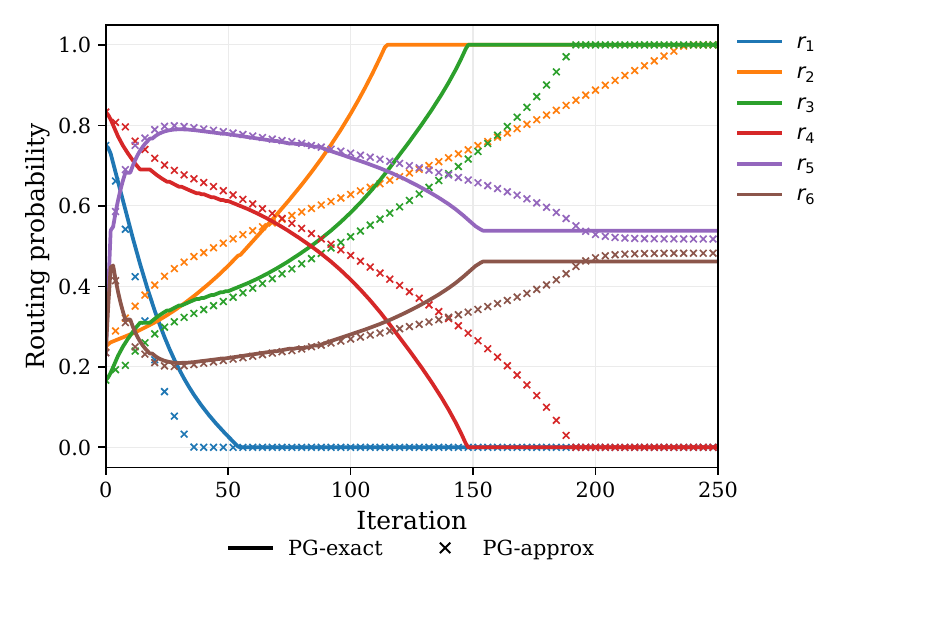}
  \caption{Time evolution of routing probabilities for PG‑exact (solid) and PG‑approx (crosses), same color per route.}
    \label{fig:pg-routing-exact-approx} 
  \end{figure}

PG-exact and PG-approx converge to approximately the same routing vector. PG-exact ends at approximately $(0,1,1,0,0.54,0.46)$, with exact $W\approx 24.402$, whereas PG-approx ends at approximately $(0,1,1,0,0.52,0.48)$, with $W_{\mathrm{approx}}\approx 23.998$. The two routing vectors differ by only approximately $0.02$ in each of the last two coordinates. The methods show similar behavior from other random initializations. Figure \ref{fig:pg-W-exact-approx} plots the objective value as a function of the number of updates (exact $W$ for PG exact, and $W_{\text{approx}}$ for PG approx), and Figure \ref{fig:pg-routing-exact-approx} plots the routing probabilities.

With the adaptive step-size rule, PG-approx converges to a vector that matches the fixed-step solution in five coordinates, but differs in the second coordinate (about $0.926$ instead of $1$); it stops after approximately $131$ iterations with a slightly larger $W_{\text{approx}} \approx 24.01$, and the exact objective at that point is $W \approx 24.37$.

\begin{figure}[t]
  \centering
    \includegraphics[width=0.6\textwidth]{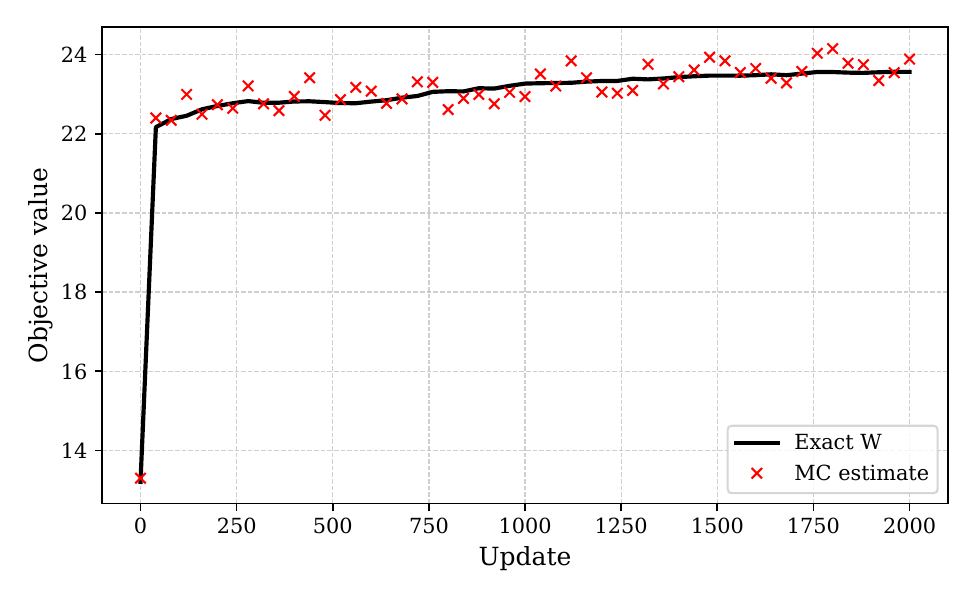}
    \caption{SAGE performance over 2000 updates (batch size 50): exact objective value (solid black) and MC estimate (red crosses).}
    \label{fig:sage-mc-exact}
\end{figure}

\begin{figure}[h!]
  \centering
    \includegraphics[width=0.6\textwidth]{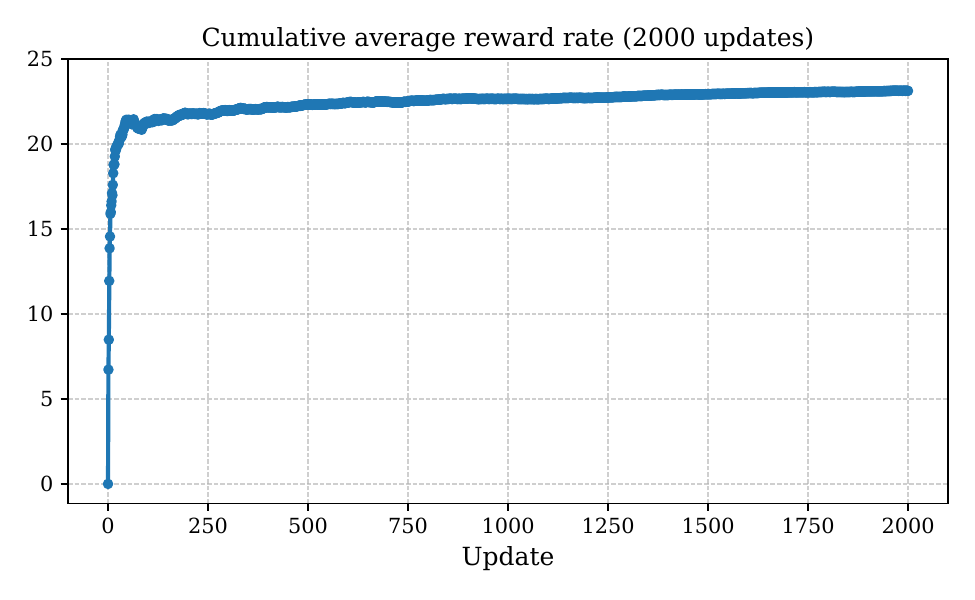}
    \caption{SAGE cumulative average reward rate over 2000 updates (batch size 50).}
    \label{fig:sage-cum}
\end{figure}

For SAGE, we run 2000 iterations with a batch size of 50, and we evaluate performance at checkpoints using Monte Carlo (10 runs of 1000 arrivals at each checkpoint) and the exact value of $W$ at the same routing vectors; we also include the cumulative average reward rate curve. Those results are shown in Figure  \ref{fig:sage-mc-exact} and in Figure  \ref{fig:sage-cum} respectively. Although SAGE does not reach the best exact value observed with PG (highest exact $W \approx 24.41$), it improves substantially from the initial point: at update $0$, exact $W \approx 13.20$, while over the last $10$ checkpoints (updates $1640$-$2000$) the MC values have mean $23.67$ (range $23.29$-$24.15$) and the exact-$W$ values have mean 
$23.54$ (range $23.48$-$23.57$).
The cumulative average reward rate curve stabilizes around the same level.

We also run the same initialization for 20000 updates. In this case, as expected, the routing probabilities are more stable and the objective is slightly higher than with 2000 updates: over the last 10 checkpoints (updates $16400$-$20000$), the MC values have mean $24.36$ 
and the exact-$W$ values have mean $24.31$ (range $24.29$-$24.32$).
This suggests that most performance gains occur early, while longer runs mainly reduce variance and improve stability. We also tested a smaller batch size of 10; as expected, this increases noise and reduces stability, but the objective value still reaches values bigger than $22.3$ after 250 updates from this initialization (which corresponds to 2500 arrivals when the batch size is 10).

Notice that starting from the deterministic initialization $(0,0,0,0,1,0)$ is admissible for PG,  whereas boundary initializations are avoided for SAGE. In the implementation, zero probabilities are clipped to $10^{-12}$, making the resulting policy nearly deterministic. Consequently, exploration becomes negligible and the estimated gradient is effectively zero, so the routing vector remains practically unchanged.

\subsection{More complex network and demand instances}\label{sec:more-complex}
We now consider larger and structurally more complex network-demand instances to illustrate how the computational tractability of PG-exact, PG-approx, and SAGE varies with the underlying model size and bottleneck structure.

\begin{figure}[t]
\centering
\includegraphics[width=0.6\linewidth]{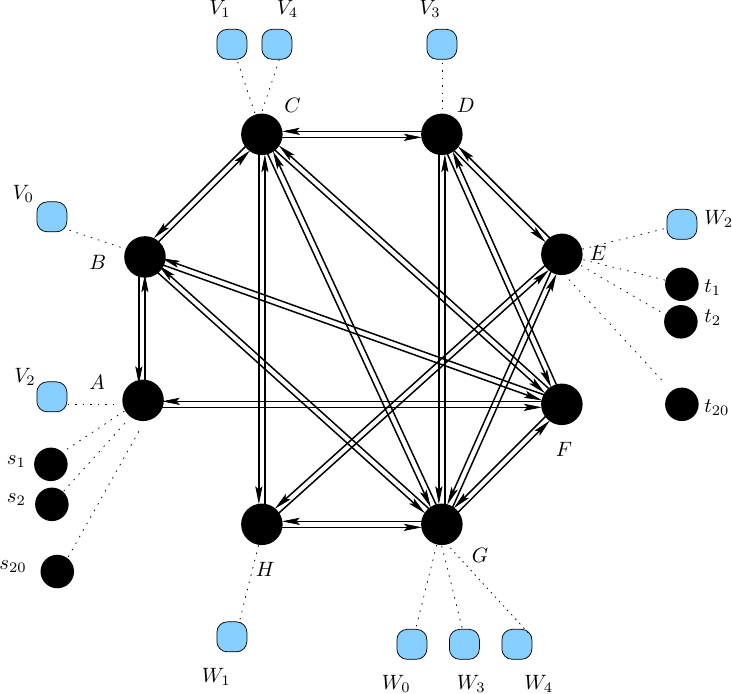}
\caption{Large network with five VNFs, where VNF $f_i$ may be executed at nodes $V_i$ and $W_i$ for all $i=0,\cdots,4$.}
\label{fig:net-huge}
\end{figure}

The instance considered here is a larger network with 96 links (40 access, 26 normal, 20 cloud, and 10 artificial), corresponding to 5 VNFs. The demand instance has 20 classes, with 3 admissible routes per class (60 admissible routes in total, or 80 routes including the rejection routes).  Figure~\ref{fig:net-huge} shows the network. The number of states exceeds 15 million, so PG-exact optimization is infeasible at this scale. In contrast, SAGE remains feasible because it relies on trajectory data. 

\begin{figure}[t]
\centering
\includegraphics[width=0.7\linewidth]{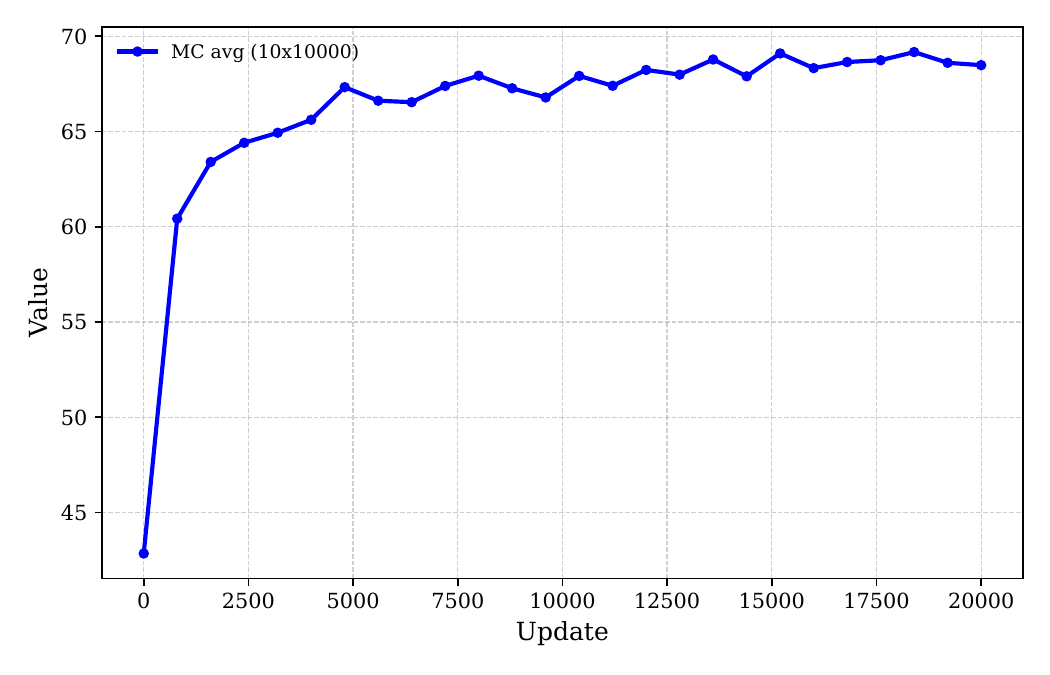}
\caption{SAGE: MC estimate of $W$ (average of 10 runs of 10,000 arrivals) versus update.}
\label{fig:sage-mc}
\end{figure}

Because the state space is prohibitively large, we only report MC estimates here, using the average of 10 runs of $10{,}000$ arrivals each. 
In our experiments, starting from a random initialization, SAGE significantly increases the Monte Carlo (MC) estimate of $W$ from $42.84$ at update $0$ to $68.48$ at update $20000$, with the MC estimates at all checkpoints after 10000 updates bigger than $67.39$; see Figure~\ref{fig:sage-mc}. 

Regarding PG-approx, in the reduced-load fixed-point equations the naive iteration
\begin{equation}
x^{(n+1)} = f\!\left(x^{(n)}\right),
\label{eq:fixed_point_no_damping}
\end{equation}
fails; it oscillates.

Notice that oscillation in fixed-point iterations can happen in three situations: when there is no fixed point, when there are multiple fixed points, and even when there is exactly one fixed point. Simple examples are:
(i) $f(0)=1$, $f(1)=0$ on $\{0,1\}$ (a 2-cycle, hence no fixed point);
(ii) $g(x)=x$ for $x\in[0,0.4]\cup[0.6,1]$ and $g(x)=1-x$ for $x\in(0.4,0.6)$ (oscillation despite the existence of fixed points);
(iii) $h(x)=1-x$ on $[0,1]$ (a unique fixed point at $x=1/2$, but the iteration oscillates unless started at the fixed point).

To mitigate this, we use damping (relaxation):
\begin{equation}
x^{(n+1)} = (1-\alpha)x^{(n)} + \alpha f\!\left(x^{(n)}\right),
\label{eq:fixed_point_damped}
\end{equation}
which often stabilizes the iteration. If $\alpha\neq 0$ and the damped iteration converges to $x$, then $x$ is also a fixed point of $f$, since
\[
x=(1-\alpha)x+\alpha f(x)\ \Rightarrow\ x=f(x).
\]

In this instance, although the iteration in \eqref{eq:fixed_point_no_damping} oscillates, using the damped version \eqref{eq:fixed_point_damped} with $\alpha=0.3$, the PG-approx run converges. Along the PG-approx trajectory, the approximate objective increases from $W_{\mathrm{approx}}=38.16$ to $63.71$ in 100 iterations. 

\begin{figure}[t]
\centering
\includegraphics[width=0.7\linewidth]{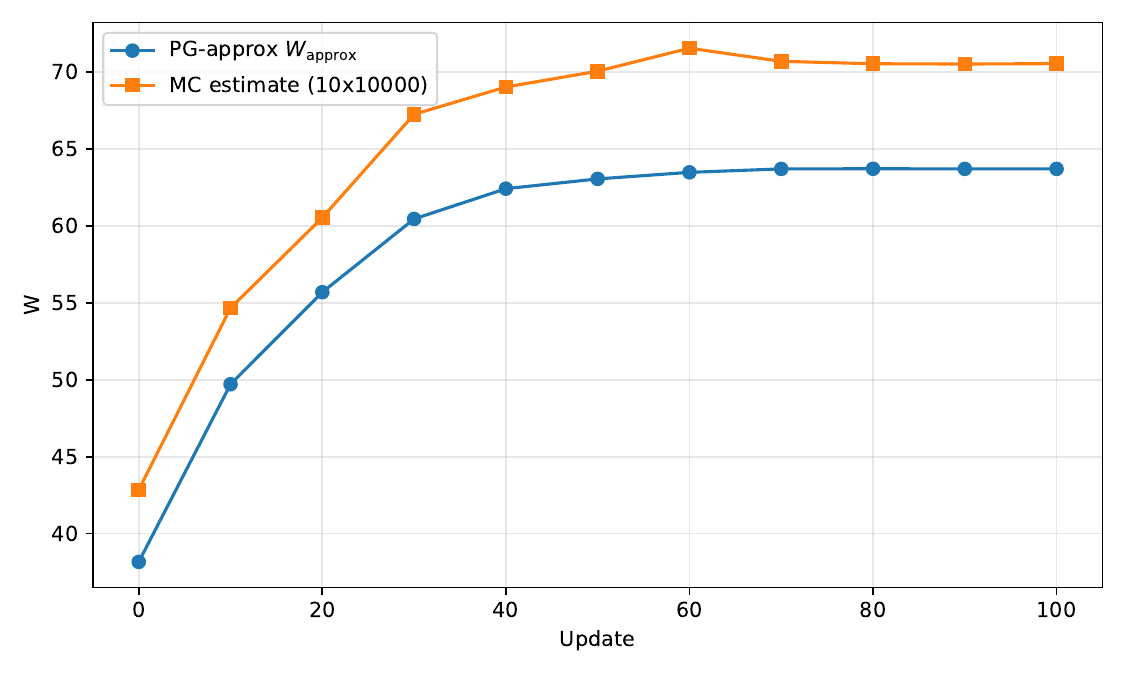}
\caption{PG-approx updates: approximate objective $W_{\mathrm{approx}}$ and MC estimate of $W$ (average of 10 runs of 10,000 arrivals).}
\label{fig:pg-mc}
\end{figure}

For comparison under the same metric, the MC evaluation of the same routing probabilities obtained with PG-approx increases from $42.84$ to $71.55$ at update $60$, and then stabilizes around $70.5$ for updates $70$-$100$. Figure~\ref{fig:pg-mc} includes both $W_{\mathrm{approx}}$ and MC values along the PG-approx updates. As we mention in the previous section with a smaller network, the number of iterations in PG-approx is considerably smaller than in SAGE.

\medskip
We remark that the reduced-load fixed-point system is an approximation. It can have multiple solutions, and even when the solution is unique it does \emph{not} guarantee accurate blocking probabilities. In particular, when the independence assumption between links is violated, we can observe large discrepancies between $W_{\mathrm{approx}}$ and exact $W$ or MC estimates of $W$.

\begin{figure}[H]
\centering
\includegraphics[width=0.9\linewidth]{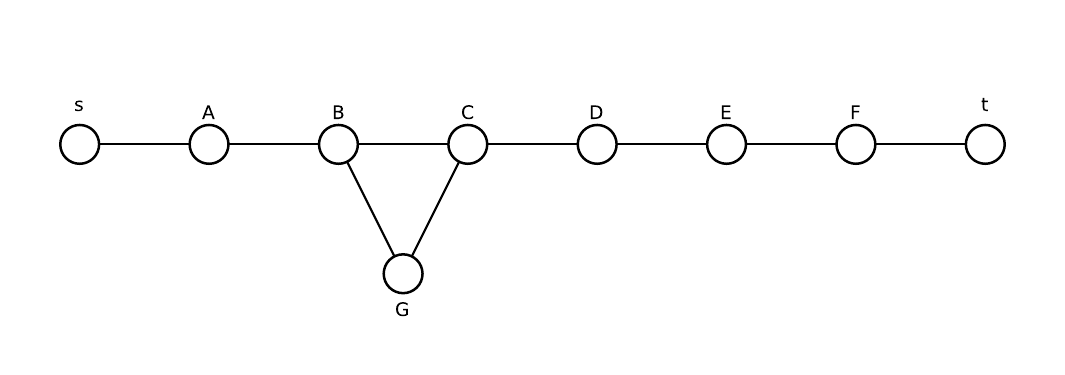}
\caption{Simple network used to illustrate the effect of independence-assumption violations on reduced-load approximations.}
\label{fig:net-line}
\end{figure}

 Consider, for example, the toy model given by the network in Figure~\ref{fig:net-line} where normal links have capacity 1, and consider only one demand class with two possible routes which share almost all links, given by Table~\ref{tab:traffic-classes-line}. Here, where the independence assumption is clearly violated, we see that, for example, at vector $(0.5,0.5)$, $W_{\mathrm{exact}}$ gives $8.00$, while $W_{\mathrm{approx}}$ is $3.94$. This means that in some cases, the exact value can exceed $W_{\mathrm{approx}}$ by more than 100\%.

\FloatBarrier
\begin{table}[H]
\begin{center}
\begin{tabular}{@{}c c c c c c c c l@{}}
\toprule
Class $k$ & $\rho$ & src & dst & $w_k$ & $f_1$ & $f_2$ & BW & routes\\
\midrule
$1$ & $4.0$ & $s$ & $t$ & $10$ & $-$ & $-$ & $1$ & $r_1 = \left\{ s, A, B, C, D, E, F, t \right\}$ \\
    &       &     &     &      &       &       &       & $r_2 = \left\{ s, A, B, G, C, D, E, F, t \right\}$ \\
\bottomrule
\end{tabular}
\caption{Characteristics of the traffic class for the line-demand example.\label{tab:traffic-classes-line}}
\end{center}
\end{table}
 
\section{Conclusion}
\label{sec:conclusion}
We have addressed the VNF-FGE problem in a stochastic setting. To determine the admission control policy and the SFC embedding policy which jointly maximize the total network revenue (within the class of state-independent policies), we have considered two schemes: projected gradient, efficient when the network topology is known, and reinforcement learning (SAGE), suitable when the topology is only partially known. In the small network example, PG-approx reaches essentially the same maximizer as the exact method, but much faster, whereas SAGE improves substantially from the initial policy but is less accurate in this instance. In the larger instance, exact evaluation is infeasible, but both methods show clear gains, with PG-approx improving the objective with fewer iterations. To stabilize the reduced-load computation in PG-approx, we used a damped fixed-point iteration. Although the reduced-load approximation can be inaccurate when the link-independence assumption is violated, SAGE can still be applied since it only uses trajectory data to update the routing parameters. 

\medskip

\label{sec:acknowledgement}
\noindent \textbf{Acknowledgement.} 
This work was supported by the ANR under the France 2030 program, grant “NF-NAI: ANR-22-PEFT-0003”.

\bibliographystyle{alpha}
\bibliography{biblio}

\appendix

\section{Proofs}
\label{app:proofs}
\subsection{Proof of Lemma \ref{lem:dW_drhok}}
\label{app:proof-lem:dW_drhok}
From \eqref{eq:obj-func-with-loss}, we have

\begin{equation}
\frac{\partial W}{\partial y_r} = w_r (1-L_r(\bC)) - \sum_{j \in \cR} w_j  y_j \, \frac{\partial L_j(\bC)}{\partial y_r}.
\label{eq:lem1-partial-derivative-W}
\end{equation}

From \eqref{eq:loss-proba}, we also have

\[
\frac{\partial L_j(\bC)}{\partial y_r}  = \frac{1}{G(\bC)^2} \, \left (
G(\bC-A\bej) \frac{\partial G(\bC)}{\partial y_r}  - G(\bC) \frac{\partial G(\bC-A \bej)}{\partial y_r}
\right ).
\]

It follows from \eqref{eq:norm-cst} that

\[
\frac{\partial G(\bC)}{\partial y_r}= \sum_{\bn \in \cS(\bC), n_r\geq1} \prod_{i \neq r} \frac{y_i^{n_i}}{n_i!} \frac{y_r^{n_r-1}}{(n_r-1)!} =  G(\bC) \sum_{\bn \in \cS(\bC-A \mathbf{e_r})}  \pi(\bn) =  G(\bC) \, (1-L_r(\bC)), 
\]

\noindent and similarly

\[
\frac{\partial G(\bC-A \bej)}{\partial y_r} =   G(\bC-A \bej) (1-L_r(\bC-A \bej)).
\]

Using the identity $G(\bC-A\bej)=G(\bC) (1-L_j(\bC))$, we obtain
\[
\frac{\partial G(\bC-A \bej)}{\partial y_r} = G(\bC) (1-L_j(\bC)) (1-L_r(\bC-A \bej))
\]
and therefore
\begin{align*}
\frac{\partial L_j}{\partial y_r}(\bC) & = \frac{1}{G(\bC)^2} \, \left \{
G(\bC)^2 (1-L_j(\bC)) (1-L_r(\bC)) - G(\bC)^2 (1-L_j(\bC)) (1-L_r(\bC-A \bej))
\right \}, \\
& =  (1-L_j(\bC)) (L_r(\bC-A \bej)-L_r(\bC)).
\end{align*}

Combining with \eqref{eq:lem1-partial-derivative-W}, we obtain

\[
\frac{\partial W}{\partial y_r} = w_r (1-L_r(\bC)) + \sum_{j \in \cR} w_j y_j \,(1-L_j(\bC)) \, \left [
(L_r(\bC) - L_r(\bC-A \bej))
\right ],
\]

\noindent as claimed.

\end{document}